\documentclass[pra,aps,showpacs,showkeys,superscriptaddress,preprint]{revtex4-2}

\usepackage{graphicx}
\usepackage{amsopn}
\usepackage{amsfonts}
\usepackage{amsmath}
\usepackage{latexsym}
\usepackage{bm}
\usepackage{amssymb}
\usepackage{color}
\usepackage{hyperref}

\usepackage[utf8]{inputenc}
\usepackage[T1]{fontenc}
\usepackage{mathptmx}
\usepackage{etoolbox}

\DeclareMathOperator{\erf}{erf}
\DeclareMathOperator{\D}{d}

\makeatletter
\def\@email#1#2{%
 \endgroup
 \patchcmd{\titleblock@produce}
  {\frontmatter@RRAPformat}
  {\frontmatter@RRAPformat{\produce@RRAP{*#1\href{mailto:#2}{#2}}}\frontmatter@RRAPformat}
  {}{}
}%
\makeatother

\begin{document}

\title{Numerical evidence of the fat tails of the probability density function of the intensity of the light propagating in a turbulent atmosphere}

\author{I.\,V.~Kolokolov}
\affiliation{Landau Institute for Theoretical Physics, RAS, \\
Semenova 1A, Chernogolovka, Moscow region, 142432 Russia.}

\author{A.\,O.~Korotkevich}
\email{A.Korotkevich@Skoltech.ru}
\affiliation{Center for Engineering Physics, \\
Skolkovo Institute of Science and Technology, \\
Bolshoy Boulevard, 30, bld. 1, Moscow, 121205 Russia.}
\affiliation{Landau Institute for Theoretical Physics, RAS, \\
Semenova 1A, Chernogolovka, Moscow region, 142432 Russia.}

\author{V.\,V.~Lebedev}
\affiliation{Landau Institute for Theoretical Physics, RAS, \\
Semenova 1A, Chernogolovka, Moscow region, 142432 Russia.}

\author{N.\,G.~Masnev}
\affiliation{Landau Institute for Theoretical Physics, RAS, \\
Semenova 1A, Chernogolovka, Moscow region, 142432 Russia.}

\author{I.\,A.~Vointsev}
\affiliation{Landau Institute for Theoretical Physics, RAS, \\
Semenova 1A, Chernogolovka, Moscow region, 142432 Russia.}

\date{\today}

\begin{abstract}
We solve a critical problem of determining the probability of optimal fluctuation of atmosphere along the optical path, which enables delivery of significant part of laser radiation to the target. The problem is directly related to currently actively developed anti-drone defense technology.
The work is on the border of optical and statistical physics, using classical approaches of fluid dynamics. In order to resolve nongaussian tails of intensity probability distribution function (PDF) enormous ensemble of hundreds of millions realizations was computed and processed.
The parallelized method of random phase screens
is used, based on the approximation of statistically independent phase shifts at screens oriented perpendicular to the propagation direction. A periodic setup is used in the lateral directions, with the initial signal profile approximately flat in the main part of the simulation box. 
We examined accurately the regimes of moderate and strong scintillations. The numerical data, based on averaging over a massive ensemble of $10^{8}$ realizations, revealed fat tails of the PDF, which are characterized by stretched exponents. Their values are in good agreement with recent theoretical predictions.
Not only both analytically predicted PDF tails were confirmed, but their ranges of applicability were significantly extended.

\end{abstract}



\maketitle

\section{Introduction}
\label{sec:introduction}
Recently reignited interest to relatively powerful laser (50-100 KWatt fiber laser, thus wavelength $\approx 1 \mu$m) radiation propagation (typical effective range is a few kilometers) in atmosphere for applied purposes~\cite{USStriker,DragonFire, China, Apollo} stimulated an investigation of methods to decrease degrading influence of diffraction and randomness for laser beam propagation in turbulent media. There was proposed a workaround~\cite{Lushnikov2018} toward defeating these phenomena: low power test beam is tracking the target and when optimal enough realization of turbulence is achieved, the power of the beam is changed to the maximum value. It is clear, that for such an approach the information about how often optimal enough configuration of turbulence can be observed is of crucial importance. This is why investigation of non-Gaussian tails of intensity probability density function (PDF) of a laser light propagating in turbulent atmosphere has turned from purely theoretical to an immediate applied problem.

This paper is dedicated to the numerical study of light propagation through a turbulent medium, such as the atmosphere. As light travels through a turbulent medium, fluctuations of the refractive index cause random diffraction, resulting in distortions of the light wave. The character of these distortions depends on the path taken by the light beam. For relatively short distances, the distortions are faint, and this regime is known as the weak scintillation regime. However, for longer distances, the beam becomes essentially distorted, such that its cross-section breaks up into individual speckles. This regime is known as the strong scintillation regime. An intermediate case can be described as one with moderate scintillations.

The methods for analyzing the statistical properties of refractive index fluctuations are based on the works of Kolmogorov, Obukhov, and Corrsin \cite{Kolm411,Kolm412,Obukhov41,Obuk49,Corr51}. They found that turbulent fluctuations of velocity and of passive fields in the turbulent flow form power-law spectra over a wide range of scales, known as the inertial interval. This led to the subsequent work by Obukhov~\cite{Obu53} on the propagation of light through a turbulent atmosphere.

Problems related to light propagation in turbulent media were extensively investigated in the second half of the twentieth century. The findings of these investigations are summarized in~\cite{AP98,Tat67,Goodman,Tat751,Ryt78,StrohbehnBook1978}. They concern a variety of setups, including different types of the waves, stratified atmosphere and so further. However, many questions, especially regarding the strong scintillation regime, remained unanswered. Recently, interest in this problem has been renewed thanks to the increased capabilities of numerical simulations. These simulations allow one to obtain detailed information about the phenomenon, e.g. see~\cite{Vorontsov2010,Vorontsov2011,Lachinova2016,Lushnikov2018,Aks19,BKLS24}.

In this study, we focus on examining tails of the PDF of light intensity at a specific point after the beam has propagated through a turbulent medium. As it was argued in the works \cite{KL23,KL24,KL25,KL25UFN}, the PDF possesses fat tails different for the regimes of moderate and strong scintillations. The tails are characterized by stretched exponents which can be related to the exponent $5/3$ of the Kolmogorov spectrum. The aim of our work is to verify the theoretical predictions through numerical simulations. Numerically obtained PDFs support analytic predictions and demonstrate order of magnitude difference for probability (see Fig.~\ref{erf_mult}) to find an intensity significantly higher than an average level and strong enough for practical applications. 

\subsection{Formulation of a problem and general relations}
\label{sec:relations}

We consider a monochromatic light wave traveling through a turbulent medium (atmosphere). The wave is described by equation for its envelope $\Psi$
\begin{equation}
i \partial_z \Psi +\frac{1}{2k_0}\nabla^2 \Psi
+k_0 \nu  \Psi=0.
\label{gain1}
\end{equation}
Here, $k_0$ is the wave vector of the light wave, $\nu$ is the deviation of the refractive index from its average value, $z$ is the coordinate along the direction of wave propagation, and $\nabla$ designates the two-dimensional gradient $(\partial_x,\partial_y)$ in the directions transverse to the $z$-axis.

The turbulent pulsations induce random fluctuations of the refractive index $\nu$, which enters all observable quantities (like intensity of the light beam at a receiver) through integrals over the coordinate $z$ along the beam path. In accordance with the theory and the empirical data \cite{Monin,Obuk49,Corr51,Tat67}, for propagation distances longer than any characteristic lateral scales: $\langle \nu (\bm r_1,z_1) \nu (\bm r_2,\bm z_2)\rangle \to
\delta(z_1-z_2) C_n^2 {\mathcal A}(r)$ and in the so called inertial interval ${\mathcal A}(0)-{\mathcal A}(r)= 1.4572\, r^{5/3}$.
The scalar field $\nu$ depends on time $t$, on $2d$ radius-vector $\bm r=(x,y)$ transverse to the direction of the wave propagation, and on the coordinate $z$ along this direction. The time derivative does not appear in the basic equation \eqref{gain1}, because, due to the high speed of light, the envelope $\Psi$ instantly adjusts to the current state of the turbulent medium. Thus, temporal variations in the refractive index cause immediate temporal variations in the electromagnetic field represented by the envelope $\Psi$. In addition, scanning over time means averaging over different realizations of the atmospheric conditions.

The turbulent pulsations induce random fluctuations of the refractive index $\nu$. The field $\nu$ enters all observable quantities (like intensity of the light beam at a receiver) through integrals over the coordinate $z$ along the beam path. These integrals can be thought of as sums of a large number of independent random variables. That is why it can be argued that the field $\nu$ has Gaussian (normal) statistics, see also Ref. \cite{Kly04}. The approximation is commonly accepted in literature.

Statistically, the fluctuations of $\nu$ can be characterized by its structure function
\begin{equation}
{\mathcal S}_2=
\langle [\nu (t,\bm r_1,z_1) -\nu (t,\bm r_2,z_2)]^2\rangle,
\label{strfu}
\end{equation}
which is the second moment of the simultaneous increment of $\nu$. Here and below the angular brackets designate averaging over time $t$ or, in other words, over realizations of the random field $\nu$. The quantity \eqref{strfu} is zero for the coinciding points and grows as the distance between the points $1$ and $2$ increases.

In accordance with the theory and the empirical data \cite{Monin}, for scales lying in the inertial interval of turbulence the structure function of the refractive index is expected to be isotropic and power-like as the structure function of any passive scalar \cite{Obuk49,Corr51,Tat67}. Thus we arrive at the following expression for the structure function \eqref{strfu}
\begin{eqnarray}
{\mathcal S}_2
=C_n^2 [(\bm r_1-\bm r_2)^2+(z_1-z_2)^2]^{1/3}.
\label{KolmOb}
\end{eqnarray}
The factor $C_n^2$ in Eq. \eqref{KolmOb} characterizes strength of the refractive index fluctuations. The exponent $1/3$ in Eq. \eqref{KolmOb} is characteristic of  the Obukhov-Corrsin description of a passive scalar \cite{Obuk49,Corr51}.

The path run by the light beam is expected to be much larger than all characteristic lateral scales. Then one can substitute
\begin{eqnarray}
\langle \nu (\bm r_1,z_1) \nu (\bm r_2,\bm z_2)\rangle \to
\delta(z_1-z_2) C_n^2 {\mathcal A}(r),
\label{delta} 
\end{eqnarray}
where $\bm r=\bm r_1-\bm r_2$. The function ${\mathcal A}$ is
\begin{eqnarray}
{\mathcal A}(r)=8.19
\int \frac{d^2q}{(2\pi)^2}
\frac{\exp(i\bm q \bm r)}{q^{11/3}}.
\label{spectrumde}
\end{eqnarray}
The $\delta$-function in Eq. \eqref{delta} is a manifestation of the shortness of the correlation length of $\nu$. The expression \eqref{spectrumde} determines the $2D$ spectrum of the field $\nu$.

The integral in Eq. \eqref{spectrumde} diverges at small $q$, therefore it should be cut off at the inverse external scale of turbulence. As a result, one finds for distances $r$ from the inertial interval
\begin{equation}
{\mathcal A}(0)-{\mathcal A}(r)= 1.4572\, r^{5/3},
\label{mathcalb}
\end{equation}
as it follows from Eq. \eqref{spectrumde}. The constant ${\mathcal A}(0)$ reflects the contribution to ${\mathcal A}$ determining by scales of the order of the external scale of turbulence. The expression in the right hand side of Eq. \eqref{mathcalb} comes from scales lying in the inertial interval. Thus the expressions \eqref{spectrumde}, \eqref{mathcalb} are correct provided $r$ is larger than the internal (viscous) scale of turbulence and smaller than its external scale.

For long propagation distances, the properties of the medium may vary along the beam path. These variations can be accounted for if we assume that the factor $C_n^2$ in Eq. \eqref{KolmOb} is a function of the distance traveled, which is $z$. The approach is correct provided the characteristic length of this variation of $C_n^2$ is larger than any transverse scales relevant to our problem. The medium in which $C_n^2$ essentially depends on $z$ is known as a stratified medium. An example of such situation occurs when a beam propagates vertically through the atmosphere.

The space correlations of the envelope $\Psi$ in the lateral directions can be characterized by the Fried parameter $r_0$ introduced in accordance with the following definition, see Ref. \cite{Fried75}
\begin{equation}
r_0^{-5/3}= 0.423 \, k_0^2 \int_0^z d\zeta\, C_n^2(\zeta).
\label{Fried}
\end{equation}
The quantity $r_0$ is the phase correlation length at the end of the beam route. For the homogeneous medium where $C_n^2$ is independent of $z$ one finds from Eq. \eqref{Fried}
\begin{equation}
r_0^{-5/3}= 0.423 \, k_0^2 z C_n^2.
\label{Fried2}
\end{equation}
The value of $r_0$ diminishes as the distance $z$ traveled by the wave grows.

Traditionally, the level of signal scintillations is characterized by a dimensionless parameter called the Rytov variance $\sigma_R^2$. For a perturbed plane wave the Rytov's variance is defined as
\begin{equation}
\sigma_R^2=2.25 \, k_0^{7/6} z^{5/6}
\int_0^z d\zeta\, (1-\zeta/z)^{5/6} C_n^2(\zeta),
\label{pla2}
\end{equation}
see, e.g., Ref. \cite{Spencer2021}. For the homogeneous medium one finds
\begin{equation}
\sigma_R^2=1.23\,  C_n^2 k_0^{7/6} z^{11/6},
\label{rytovd}
\end{equation}
after taking the integral in Eq. \eqref{pla2}.

\subsection{Statistics of intensity}
\label{sec:pdfintensity}

In this section we consider statistical properties of the light intensity $I=|\Psi|^2$ taken at a point inside the light beam. Statistical properties of a stochastic quantity, such as intensity $I$, can be described in terms of its probability density function (PDF), which determines the probability of observing a value of this quantity within a certain range. General properties of probability density functions can be found in classical monographs such as \cite{Feller}, for example. In this article, we focus on the probability density function of the intensity $I$, denoting it as $P(I)$. Note, that $P(I)$ is obviously nonnegative.

The PDF $P(I)$ is defined on the interval $0<I<\infty$ and is normalized to unity
\begin{equation}
\int_0^\infty dI\, P(I)=1.
\nonumber
\end{equation}
The relation implies that the total probability of observing a value of $I$ is equal to one. One can introduce the moments of $I$, which are averages $\langle I^n \rangle$. In terms of the probability density function, the moments are determined by the integrals
\begin{eqnarray}
\langle I^n \rangle
=\int_0^\infty dI\, I^n P(I).
\label{moments33}
\end{eqnarray}
The moments of $I$ are, obviously, positive. The first moment
\begin{equation}
I_0=\int_0^\infty dI\, I P(I),
\label{firstm}
\end{equation}
is no other than the average value of the intensity $I$.

The equation \eqref{gain1} is linear in $\Psi$. Therefore, all the results obtained for a given initial profile of $\Psi$ can be easily recalculated using a rescaled initial profile (the profile obtained by multiplying the given profile by a constant). Particularly, one can assert that the PDF $P(I)$ is a function of $I/I_0$.

Further we are interested in probability to observe abnormally large values of the intensity, $I\gg I_0$. The probability is determined by the tails of the PDF $P(I)$ corresponding to $I\gg I_0$. The structure of the tails can be expressed in terms of the high moments \eqref{moments33}, where $n\gg1$, as well. Analytically, the tails are examined in Refs. \cite{KL23,KL24,KL25,KL25UFN}. Let us outline the results obtained in these works.

In the regime of weak scintillations, where $\sigma_{R}^2 \ll 1$, the envelope $\Psi$ is typically weakly perturbed compared to wave propagation in homogeneous media. Therefore, it is possible to analyze corrections to observable quantities related to random diffraction using the perturbation theory, which is a series expansion in $\nu$. In terms of the intensity $I$, the perturbation theory is valid if $|I-I_0|\ll I_0$. Since in the main order the difference $I-I_0$ is proportional to $\nu$, and $\nu$ has a Gaussian distribution, the difference $I-I_0$ also has a Gaussian distribution in this regime. In terms of the PDF it is written as
\begin{equation}
\ln P(I) \sim \mathrm{const}- \frac{1}{\sigma_R^{2}}\left(\frac{I-I_0}{I_0}\right)^2.
\label{gaus}
\end{equation}
The factor at $(I-I_0)^2$ follows from Eq. \eqref{delta} and is in accordance with the results of Refs. \cite{Tat67,Pro74,Char94}. The moments $\langle I^n \rangle$ in the regime are close to $I_0^n$, if $n$ is small enough, $n\ll \sigma_R^{-2}$.

In the case of strong scintillation, when $\sigma_R^2 \gg 1$, the envelope $\Psi(z)$ is a sum of contributions caused by diffraction on a large number of randomly distributed fluctuations in $\nu$. As a result, $\Psi$ has Gaussian statistics due to the central limit theorem. By recalculating the Gaussian statistics to the statistics of $I$, we obtain the exponential PDF
\begin{equation}
P(I)=I_0^{-1} \exp(-I/I_0) .
\label{poisson}
\end{equation}
Then the moments of $I$ can be easily calculated, $\langle I^n \rangle = n! \, I_0^n$. Corrections to the probability density function \eqref{poisson} were examined in Refs. \cite{ZKT77,Char94,KLL20}. The results obtained in the works mean that the PDF \eqref{poisson} is valid provided
\begin{equation}
I \ll I_0 (\sigma_R^2)^{2/5}.
\label{crit1}
\end{equation}
Note the narrowness of \eqref{poisson} applicability interval due to the small power $1/3$ in the criterion \eqref{crit1} and relatively small distances (several Rytov's lengths for practical applications).

Outside the applicability conditions of the expressions \eqref{gaus}, \eqref{poisson} the probability density function of $I$ has two different ``fat'' tails characterized by the so-called stretched exponents. The dependence of the PDF on $I$ in this case is written as
\begin{equation}
P\propto\exp\left[-(I/I_\diamond)^\beta\right],
\label{stretch}
\end{equation}
where $I_\diamond$ and $\beta$ are some positive parameters. The parameter $\beta$ is known as the stretched exponent.

The first tail occurs in the case of strong scintillations, where $\sigma_R^2\gg 1$. The asymptotic form \eqref{stretch} in this case is characterized by the following parameters
\begin{equation}
\beta={7}/{13}, \quad
I_\diamond \sim I_0 (\sigma_R^2)^{-12/35}.
\label{outline5}
\end{equation}
The tail \eqref{outline5} is realized at the conditions
\begin{eqnarray}
I_0 (\sigma_R^2)^{2/5} \ll I \ll I_0 (\sigma_R^2)^{132/5}.
\label{cond713}
\end{eqnarray}
Note the large power of $\sigma_R^2$ in the upper limit of the applicability of the tail \eqref{outline5}.

There exists an additional tail of the probability density function of $I$, realized for an arbitrary value of the quantity $(\sigma_R^2)$. It is determined by the following parameters
\begin{eqnarray}
\beta={7}/{12}, \quad
I_\diamond \sim I_0 (\sigma_R^2)^{12/7}.
\label{tail1}
\end{eqnarray}
The region where the tail \eqref{tail1} is realized depends on the value of the parameter $(\sigma_R^2)$. If $(\sigma_R^2)\ll1$ then the tail \eqref{tail1} is realized provided $I\gg I_0$. If $(\sigma_R^2)\gg 1$ then the applicability region of the tail \eqref{tail1} is $I \gg I_0 (\sigma_R^2)^{132/5}$. Thus, it is shifted to extremely large values of $I$.

\begin{figure}
\begin{center}
\includegraphics[width=0.5 \textwidth]{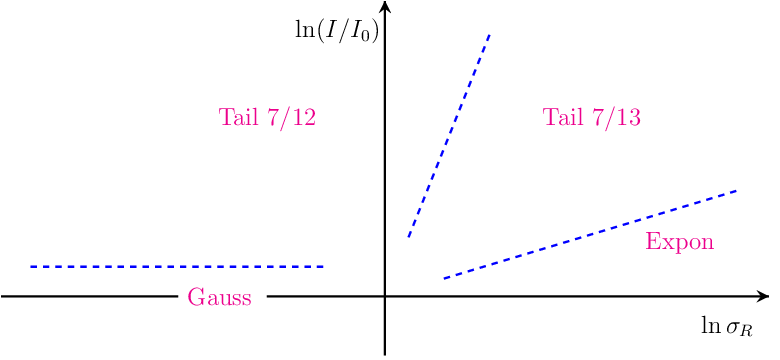}
\end{center}
\caption{Regions corresponding to different behaviors of $P(I)$.}
 \label{fig:phased}
 \end{figure}

The presented results are summarized in Fig. \ref{fig:phased} illustrating the regimes of $P(I)$ on the plane $\ln(I/I_0)$ versus $\ln\sigma_R$. There the regions corresponding to different behaviors of the probability density function $P(I)$ are drawn schematically and separated by the dashed lines. The Gaussian probability density function of $I$ peaked around $I=I_0$ is designated as ``Gauss''. The exponential probability density function \eqref{poisson} is designated as ``Expon''. The tail \eqref{tail1} is designated as ``Tail 7/12'' and the tail \eqref{outline5} is designated as ``Tail 7/13''.

\section{Methods}
\label{sec:algorithm}
For numerical simulations of~\eqref{gain1} we implemented a version of the standard random screens approach. Here are some details of the numerical algorithm and setup used for computations.
Specifically, we are roughly following the article \cite{Lushnikov2018} or, more specifically, its arXiv version \cite{Lushnikov2017}, which contains more details about the generic algorithm. Modifications have been made to the algorithm in order to make it more efficient for parallel processing and ensure necessary statistical properties for parallel implementation. We apply standard method of random phase screens \cite{AP98} based on the approximation of statistically independent phase jumps at periodically situated screens. This technique is a flavor of symmetrized (second order) Fourier split-step method, originally used and briefly described in Refs.~\cite{TJ1972,HT1973} with the first detailed description in Ref.~\cite{TA1984}, which is in turn a variant of the Strang's operator splitting, see Ref.~\cite{Strang1968}. Recent description of the split-step method and its comparison with other approaches, accompanied by detailed analysis of its strong and weak sides can be found in Ref.~\cite{SDKL2021}.

The idea behind the split-step method is to organize the numerical solution of \eqref{gain1} as alternating refraction and diffraction steps. The random field $\nu$ is represented as a series of infinitely thin screens. Passing through the screen the envelope $\Psi$ acquires a phase shift
\begin{equation}
\Psi\to \exp(iS) \Psi,
\label{screen}
\end{equation}
where $S(\bm r)$ is a random variable with the correlation function
\begin{equation}
\langle S(\bm r_1) S(\bm r_2)\rangle
=k_0^2 C_n^2 \Delta z {\mathcal A}(\bm r_1-\bm r_2).
\label{screen2}
\end{equation}
The function ${\mathcal A}$ is pair correlator of refraction index fluctuations~\eqref{spectrumde}, which determines the $2D$ spectrum of the field $\nu$
and $\Delta z$ is the separation between the screens. The relation \eqref{screen2} is obtained 
from the expression
\begin{equation}
S=k_0 \int_0^{\Delta z} dz\, \nu,
\nonumber
\end{equation}
which is the effective phase shift on the distance $\Delta z$. The propagation of the envelope $\Psi$ from a screen to the next one is free diffraction governed by the equation
\begin{equation}
i \partial_z \Psi +\frac{1}{2k_0}\nabla^2 \Psi=0,
\label{screen3}
\end{equation}
which is Eq. \eqref{gain1} with $\nu=0$.

In the $XY$-plane we consider square domain $L \times L$ with periodic boundary conditions. Then one deals with the discrete set $k_x=2\pi n/L$, $k_y=2\pi m /L$ of the wave vectors, where $n, m$ are integer numbers. It is convenient to perform the diffraction step in terms of Fourier components of the field $\Psi$, $\tilde\Psi(\bm k)$. Then it is reduced to the factor
\begin{equation}
\tilde\Psi(z+\Delta z,\bm k)
=\exp\left(-i\frac{\Delta z}{2k_0}k^2\right)
\tilde\Psi(z,\bm k),
\label{screen4}
\end{equation}
for each Fourier component. To pass from $\Psi$ to $\tilde \Psi$ and to return to $\Psi$ we use the fast Fourier transform.

The computational procedure contains $K$ elementary steps, where $K$ is the number of random screens. Each elementary step gives an evolution of the envelope $\Psi$ inside a stratum of width $\Delta z=z/K$, where $z$ is the total distance traveled by the beam. The elementary step consists of sequential combination of half of the diffraction step (\eqref{screen4} for distance $\Delta z/2$), the full refraction step \eqref{screen}, followed by the second half of diffraction step \eqref{screen4} for distance $\Delta z/2$). The scheme results in a second order method (symmetrized split-step), which requires alternating forward and backward Fourier transforms.

The random function $S$ for each elementary step is constructed as the sum
\begin{eqnarray}
S(\bm r)=\sum_{mn} S_{nm} \exp(2\pi i m x/L+2\pi i n y/L),
\label{screen5}
\end{eqnarray}
where $n, m$ are integer numbers, lying in the interval $-N/2<m<N/2$, $-N/2<n<N/2$. Here $N$ is an even number, its value determines accuracy of the computational scheme. The coefficients $S_{mn}$ are statistically independent random quantities with the variances
\begin{eqnarray}
\langle |S_{mn}|^2 \rangle=
\frac{8.19}{k_{mn}^{11/3}}
\Delta z \frac{C_n^2}{L^2},
\label{screen6} 
\end{eqnarray}
where $k_{mn}^2 = (2\pi m/L)^2 + (2\pi n/L)^2$ in accordance with Eq. \eqref{spectrumde}.

To ensure validity of Eq. \eqref{screen6} we take
\begin{equation}
S_{mn}=\left(\frac{8.19}{k_{mn}^{11/3}}
\Delta z \frac{C_n^2}{L^2}\right)^{1/2} \xi_{mn}.
\label{screen7}
\end{equation}
Here $\xi_{mn}$ are uncorrelated complex Gaussian random variables with unitary variances
\begin{equation}
\langle |\xi_{mn}|^2\rangle =1.
\label{xi_norming}
\end{equation}
The variables are subject to the condition $\xi_{-m,-n}=\xi^\star_{mn}$ (where star means complex conjugation) ensuring real value of $S(\bm r)$. It allows one to generate noise for only half of the harmonics. The generation of $S(\bm r)$ is done using the complex-to-real discrete Fourier transform (DFT) subroutine from the FFTW3 library \cite{FFTW3}, which automatically satisfies the above condition.

The Gaussian random numbers $\xi_{mn}$ are generated by Box-Muller method \cite{BM1958}, which uses (pseudo-)random numbers uniformly distributed in the interval $[0,1]$ generated using the Ranlux algorithm \cite{Luecher1994}, specifically implementation from the GNU Scientific Library~\cite{GSL} (the latest and optimized implementation of Ranlux can be found here \cite{Ranlux}). The choice of random numbers generator was to ensure an absence of correlations in parallel threads, each with its own random number generator initialized with a different seed. Just a note: if one uses two real Gaussian random numbers from Box-Muller method (with zero expectation and unit variance) to generate a complex Gaussian random number (one for real and other for imaginary parts) then one should divide the result by $\sqrt2$ to maintain \eqref{xi_norming}.


In our simulations a configuration with $K=20$ statistically independent screens is used, which are equidistantly distributed along the beam path. This setup corresponds to a statistically homogeneous medium. In the simulations presented here, in $XY$-plane we use the square $L\times L$ domain where { $L = 2.765\;\text{m}$} with the periodic boundary conditions for both directions. Unless stated otherwise, when we discuss resolution in this section, we are talking about the $XY$-plane.

The initial field is defined as a plane wave, smoothly tapered near the computational boundaries to suppress edge artifacts. The initial value of the envelope $\Psi$ inside the box $L\times L$ is taken as
\begin{eqnarray}
\Psi(\boldsymbol{r},0) = \frac{1}{4} \left[ \tanh\!\left(\frac{x - L/2}{l}\right) - \tanh\!\left(\frac{x + L/2}{l}\right) \right]
\nonumber \\
\times \left[ \tanh\!\left(\frac{y - L/2}{l}\right) - \tanh\!\left(\frac{y + L/2}{l}\right) \right]. \qquad
\label{initial}
\end{eqnarray}
The tapering scale $l$ is chosen to satisfy two criteria: it must be large compared to the grid spacing to ensure numerical smoothness, yet sufficiently small that the field approximates a plane wave over the central region from which statistical data are extracted. In our simulations { $l = 0.1\;\text{m}$}. Numerical verification confirms that the resulting statistical distributions are insensitive to the precise details of this tapering, provided the initial profile remains effectively planar within the sampling region.

In modeling wave propagation through atmospheric turbulence, the essential quantity is not the individual physical parameters but rather their dimensionless combination, expressed as the Rytov dispersion $\sigma_R^2$~\eqref{pla2}.
Consequently, the simulation outcome $P(I)$ is invariant under an exchange between varying the propagation distance $z$ and varying the refractive-index structure constant $C_n^{2}$, as both equivalently modify $\sigma_R^2$. For numerical convenience, the propagation distance is held constant at {$z = 7\;\text{km}$}, while $C_n^{2}$ is varied to access different turbulence regimes. Below we use the designation $z_{\text{Rytov}}$ for the length where $\sigma_R^2=1$, at a given $C_n^2$.

The optical wavelength is fixed at {$2\pi/k_0=\lambda = 1.064\;\mu\text{m}$}, one of the typical configurations for powerful fiber-lasers like the ones in discussed applications, see Refs. \cite{USStriker,DragonFire,China,Apollo}. The parameter $C_n^{2}$ is taking to be {$0.91 \times 10^{-15}\;\text{m}^{-2/3}$, $6.9 \times 10^{-15}\;\text{m}^{-2/3}$, $17.4 \times 10^{-15}\;\text{m}^{-2/3}$}, corresponding to the normalized propagation distance $z/z_{\text{Rytov}}$ equal to $1$, $3$, $5$. The turbulence free diffraction divergence of the beam can be estimated as {$\sqrt{\lambda z} < 0.1 \text{m}$} for distances interesting to us in this paper and for applications. Therefore, it can be disregarded in our processing.

The spatial grid resolution is dictated by the need to resolve the correlation length $r_0$ of the envelope $\Psi$~\eqref{Fried}.
The value of $r_0$ diminishes as the distance $z$ traveled by the wave grows.
For the cases where $z/z_{\text{R}}$ is equal to $1$, $3$, $5$ the parameter $r_0$ is equal to {$6.5\;\text{cm}$, $2.0\;\text{cm}$, $1.1\;\text{cm}$}, respectively. This scale must exceed the grid spacing to accurately capture the envelope statistics. As the turbulence strength increases, a finer grid resolution becomes necessary. For $z/z_{\text{R}} = 1$, a grid of $1024 \times 1024$ points proves sufficient; however, for $z/z_{\text{R}} = 5$, a grid of at least $4096 \times 4096$ points is required. Statistical convergence is achieved using a massive ensemble of $\approx 10^8$ independent realizations.

\begin{figure}
\begin{center}
\includegraphics[width=3.37in]{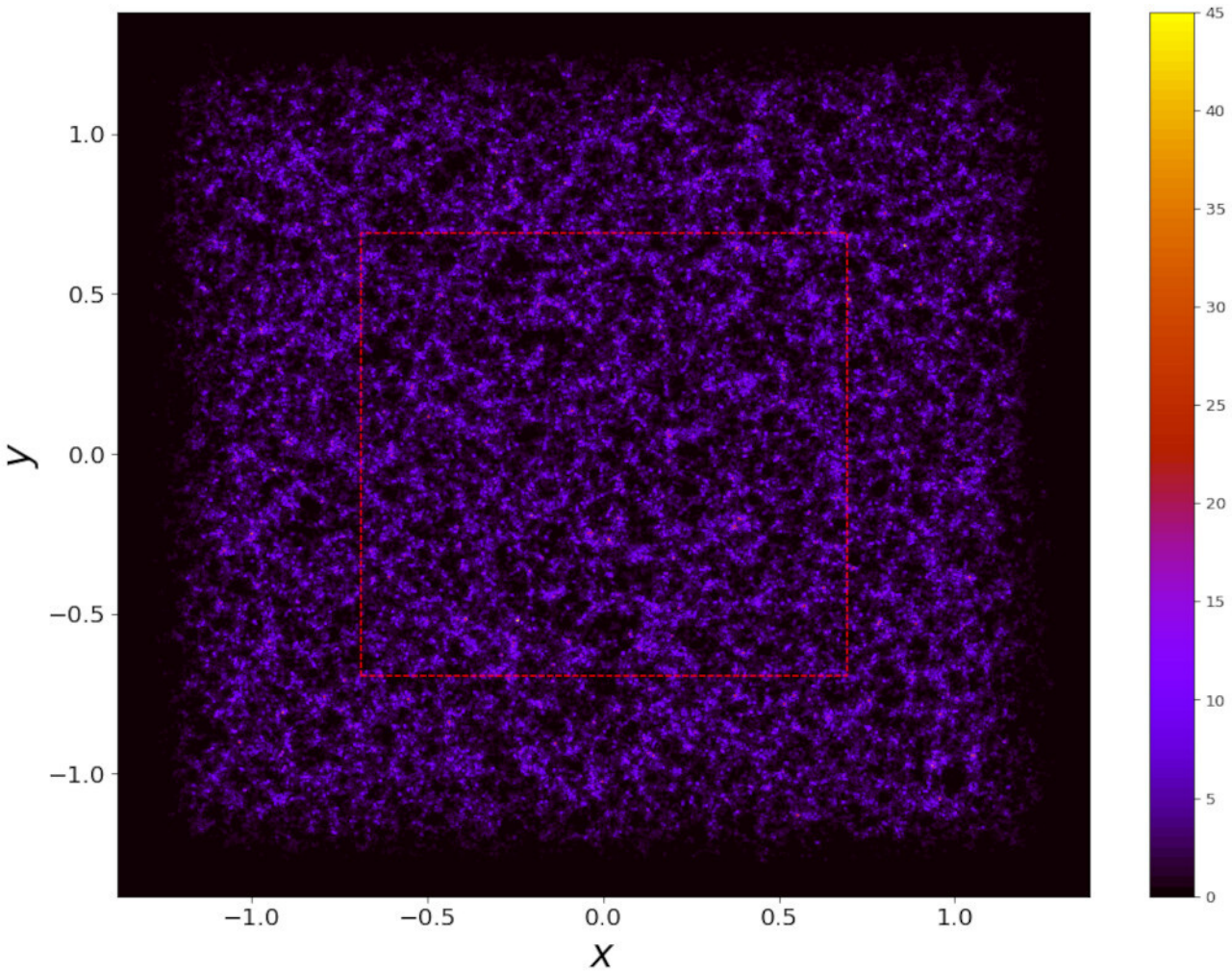}
\end{center}
\caption{A snapshot of the intensity field at the end of the beam path. Data are collected from the region bounded by the red dashed curve.}
 \label{fig:statc}
 \end{figure}
 
The numerical procedure yields an intensity distribution across a finite plane. A central subregion, corresponding to half the linear dimension of the full box, is selected for statistical analysis, as illustrated in Fig.~\ref{fig:statc}. This subregion is deliberately chosen to be smaller than the total box size to mitigate potential boundary artifacts and edge effects that could bias the statistical outcomes. Given that the incident wavefront is planar across this selected domain, all intensity values within it are considered statistically homogeneous.

The data from this central region is used to construct a histogram for intensity $I$. Statistical uncertainties in the histogram are quantified using the standard Poisson estimate: for a bin \(k\) with a count of \(N_k\), the uncertainty in the estimated probability density is given by \(\sigma_{P_k} = \sqrt{N_k} / \sum_{k} N_k\). Taking into account two possible tails~\eqref{tail1}
and~\eqref{outline5},
we need to distinguish which one of them gives a better fit in every case.

\section{Results}

In modeling wave propagation through atmospheric turbulence, the essential quantity is not the individual physical parameters but rather their dimensionless combination, expressed as the Rytov dispersion $\sigma_R^2$ introduced in Eq. \eqref{rytovd}. Consequently, the simulation outcome $P(I)$ is invariant under an exchange between varying the propagation distance $z$ and varying the refractive-index structure constant $C_n^{2}$, as both equivalently modify $\sigma_R^2$. For numerical convenience, the propagation distance is held constant at { $z = 7\;\text{km}$}, while $C_n^{2}$ is varied to access different turbulence regimes. $20$ random screens were used in all the cases.

The optical wavelength is fixed at {$\lambda = 1.064\;\mu\text{m}$}, one of the typical configurations for powerful fiber-lasers like the ones in discussed applications, see Refs. \cite{USStriker,DragonFire,China,Apollo}. The parameter $C_n^{2}$ is adjusted to give the desired normalized propagation distances $z$ equal to $z_{\text{R}}$, $3z_{\text{R}}$, and $5z_{\text{R}}$. Specific values of modeling parameters for every case are given in Table~\ref{tab:numerical_setup}. The turbulence free diffraction divergence of the beam can be estimated as {$\sqrt{\lambda z} \lesssim 0.1 \text{m}$} for distances interesting to us in this paper and for applications. Therefore, it can be disregarded in our processing. The spatial grid resolution is dictated by the need to resolve the correlation length of the beam envelope, given by Fried number~\eqref{Fried2} $r_0$. This scale must exceed the grid spacing to accurately capture the envelope statistics. As the turbulence strength increases, a finer grid resolution becomes necessary. Statistical convergence is achieved using massive ensembles of $\approx 10^{8}$ independent realizations.
\begin{table}
\center
\caption{\label{tab:numerical_setup}Parameters of numerical simulations.}
\begin{tabular}{|c|c|c|c|c|}
\hline
$z/z_{\text{R}}$ & Resolution & \# of realizations & $C_n^2,\; \times 10^{-15}\;\text{m}^{-2/3}$ & $r_0,\;\text{cm}$ \\
\hline
1 & $1024\times 1024$ &  $\approx 10^{8}$ &  $0.91 $ & $6.5$\\
\hline
3 & $2048\times 2048$ &  $\approx 10^{7}$ &  $6.9 $ & $2.0$\\
\hline
5 & $4096\times 4096$ &  $\approx 10^{6}$ &  $17.4 $ & $1.1$\\
\hline
\end{tabular}
\end{table}

\begin{figure}
\begin{center}
\includegraphics[width=0.5\textwidth]{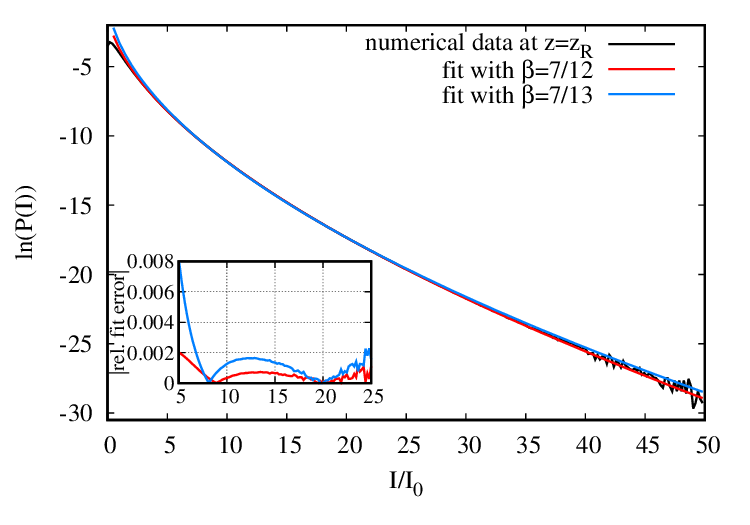}
\end{center}
\caption{Logarithm of the computed PDF of intensity $I$ for $z=z_{\text{R}}$ (black line). Red and blue lines show fits with $a I^{7/12} + b$ and $c I^{7/13} + d$ correspondingly. Inset shows relative fit mismatch for these two functions. In accordance with the theory, tail ${7/12}$ gives a better fit.}
 \label{fig:z_1screen20}
 \end{figure}

\begin{figure}
\begin{center}
\includegraphics[width=0.5\textwidth]{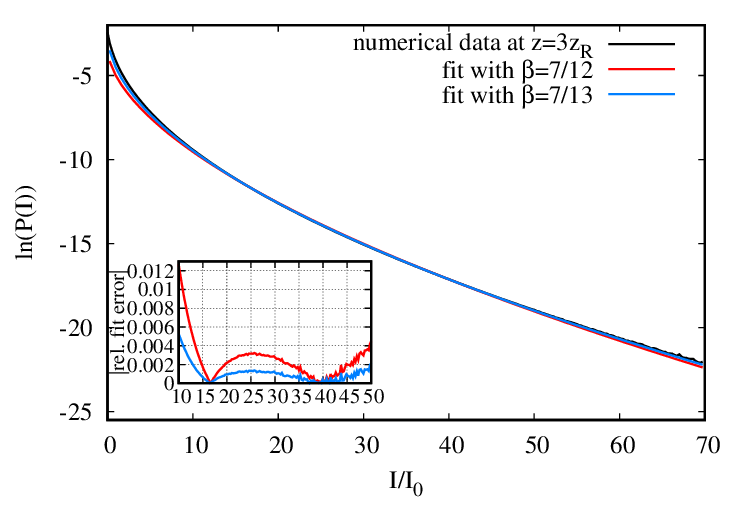}
\end{center}
\caption{Logarithm of the computed PDF of intensity $I$ for $z=3z_{\text{R}}$ (black line). Red and blue lines show fits with $a I^{7/12} + b$ and $c I^{7/13} + d$ correspondingly. Inset shows relative fit mismatch for these two function. As predicted, tail ${7/13}$ provides a better fit.}
 \label{fig:z_3screen20}
 \end{figure}

\begin{figure}
\begin{center}
\includegraphics[width=0.45\textwidth]{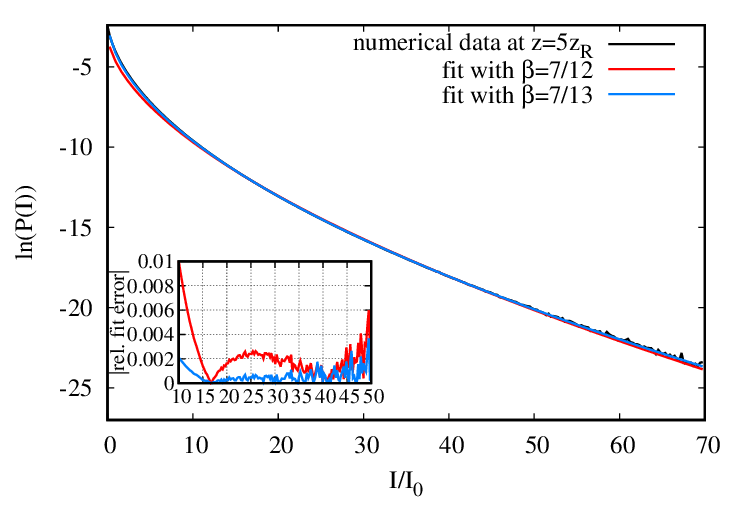}
\end{center}
\caption{Logarithm of the computed PDF of intensity $I$ for $z=5z_{\text{R}}$ (black line). Red and blue lines show fits with $a I^{7/12} + b$ and $c I^{7/13} + d$ correspondingly. Inset shows relative fit mismatch for these two function. In accordance with the theory, tail ${7/13}$ gives better fit with lower errors and is visually indistinguishable from the numerical results everywhere up to noise.}
 \label{fig:z_5screen20}
\end{figure}

Here we present histograms for the intensity $I$ obtained for all three values of $z$. The histograms coincide up to factors with the PDF's $P(I)$. The results are shown in Figs. \ref{fig:z_1screen20}-\ref{fig:z_5screen20}. In all cases average intensity $I_0=1$. It should be noted, that if we consider distance $z=m z_{\text{R}}$, where $m$ is some real number, then according to definition of $z_{\text{R}}$ and using Eq. \eqref{rytovd} we conclude that the Rytov variance is $\sigma_R^2 = m^{11/6}$.

 The case $z=z_{\text{R}}$ corresponds to moderate scintillations since then $\sigma_R^2 = 1$ (by definition of the length $z_{\text{R}}$). It is reasonable to expect the tail $7/12$ in this case. For $z=3 z_{\text{R}}$ and $z=5 z_{\text{R}}$ the Rytov's variances are $\sigma_R^2\approx 7.5$ and $\sigma_R^2\approx 19$, respectively. These values correspond to the regime of strong scintillations. Therefore one expects the tail $7/13$ in these cases.
 
The results of simulations for $z=z_{\text{R}}$ are presented in Fig.~\ref{fig:z_1screen20}. We observe the maximum near the average value $I=1$. Also one can observe the ``fat'' tail for large $I$. Starting from $I \gtrsim 30$ the data become quite noisy, so we have limited range of intensities $5\le I\le 25$ where the condition $I \gg 1$ is satisfied and data without too much noise for a reasonable fit are contained. From visual analysis of the left and right ends of distribution one can say that $7/12$ tail provides a better fit in accordance with the theory. The final sum of the squares of the residuals for the fit in the region $I \in [5;25]$ with $7/12$ tail is $> 5$ times lower, than for $7/13$ tail. Asymptotic standard error (ASE) for coefficient $a$ is twice smaller, than for $c$. Practically everywhere in the region of the fit the relative error of the fit for $7/12$ tail is approximately four times lower, than the one for $7/13$ tail (see inset in Fig.~\ref{fig:z_1screen20}). So our initial observation that $\beta=7/12$ is the better fit than $\beta=7/13$ is supported by all the data. Thus we have quite strong numerical support for formula~\eqref{tail1}.

The results of simulations for $z=3z_{\text{R}}$ are presented in Fig.~\ref{fig:z_3screen20}. The ``fat'' tail for large $I$ is clearly visible. Starting from $I \gtrsim 50$ the data become relatively noisy, so we have to use range of intensities $10\le I\le 50$ in order to satisfy condition $I \gg 1$, which is required by~\eqref{outline5}, and use data without significant noise for a reasonable fit. Even visual analysis of the left and right ends of distribution demonstrates that $\beta=7/13$ tail provides a better fit. The final sum of the squares of the residuals for the fit in the region $I \in [10;50]$ with $7/12$ tail is six times higher, than the one for $7/13$ tail. ASE for coefficient $a$ is $>2.5$ times higher, than for $c$. Practically everywhere in the region of the fit the relative error of the fit for $7/12$ tail is approximately two times higher, than the one for $7/13$ tail (see inset in Fig.~\ref{fig:z_3screen20}). Thus, the visual observation that $\beta=7/13$ gives the better fit than $\beta=7/12$ is supported by all parameters and one has a strong support for formula~\eqref{outline5} even on the brink of its range of applicability.

Finally, we consider the case $z=5z_{\text{R}}$, the results of simulations are presented in Fig.~\ref{fig:z_5screen20}. One can observe the ``fat'' tail for large $I$. In order to keep noise out of the fit region, we consider $I \le 50$. Because of that limit on high intensities and to still have a reasonable range for a fit we will consider $10\le I\le 50$ which simultaneously satisfies condition $I \gtrsim 3$ and still contains data without too much noise for a reasonable fit. From visual analysis of the left and right ends of distribution one can say that $7/13$ tail provides a better fit in accordance with the theory. The final sum of the squares of the residuals for the fit in the region $I \in [10;50]$ with $7/12$ tail is almost 7 times higher, than for $7/13$ tail. ASE for coefficient $a$ is more than twice higher, than for $c$. Practically everywhere in the region of the fit the relative error of the fit for $7/12$ tail is approximately five times higher, than the one for $7/13$ tail (see inset in Fig.~\ref{fig:z_5screen20}). 
According to Eq. \eqref{outline5} coefficient $c$ in the fit $c I^{7/13} + d$ for $7/13$ tail has to scale as $c= -1/I_{\diamond}^{7/13} \sim-(\sigma_R^2)^{12/65}$. The value for $c$ obtained from the fit for $z=3z_{\text{R}}$ is $c\approx -2.00$ while for $z=5z_{\text{R}}$ it is $c\approx -2.20$. Using value of $c$ from $3z_{\text{R}}$, scaling $(\sigma_R^2)^{12/65}$ suggests for $c$ at $5z_{\text{R}}$ the value $-2.38$ which is only $7.5\%$ off, which is pretty close, taking into account the fact, that $\sigma_R^2\approx 7.5$ (the case $z=3z_{\text{R}}$) is near the edge of theoretical range of applicability of~\eqref{outline5}. Thus our initial hypothesis that $\beta=7/13$ is the better fit than $\beta=7/12$ is confirmed by all the data and we have evident support for formula~\eqref{outline5}.

\subsection{Detailed errors of the fitting functions}
 For nonlinear least squares fit in all the cases we used Marquardt-Levenberg algorithm, specifically implementation from Gnuplot~\cite{Gnuplot}. Taking into account that errors estimations in such a fit are very approximate~\cite{GnuplotFitErrors}, in order to distinguish between $7/12$ and $7/13$ tails we compared total sum of residuals, root mean squared residual, and errors in coefficients in order to determine whether $a I^{7/12} + b$ or $c I^{7/13} + d$ provides a better fit.
 
\textbf{Result of simulations for $z=z_{\text{R}}$:} From visual analysis of the left and right ends of distribution one can say that $7/12$ tail provides a better fit in accordance with the theory. The final sum of the squares of the residuals for the fit in the region $I \in [5;25]$ with $a I^{7/12} + b$ is $\approx 7.9\times 10^{-3}$, while for the $c I^{7/13} + d$ it is $\approx 4.5\times 10^{-2}$. Root mean square of the residuals are $\approx 8.8\times 10^{-3}$ and $\approx 2.1\times10^{-2}$ correspondingly. Asymptotic standard error for coefficient $a$ is $\pm 0.03$\%, while for coefficient $c$ it is $\pm 0.06$\%.

\textbf{Result of simulations for $z=3z_{\text{R}}$:} Even visual analysis of the left and right ends of distribution demonstrates that $\beta=7/13$ tail provides a better fit. The final sum of the squares of the residuals for the fit in the region $I \in [10;50]$ with $a I^{7/12} + b$ is $\approx 0.24$, while for the $c I^{7/13} + d$ it is $\approx 4.0\times 10^{-2}$. Root mean square of the residuals are $\approx 4.1\times 10^{-2}$ and $\approx 1.7\times10^{-2}$ correspondingly. Asymptotic standard error for coefficient $a$ is $\pm 0.13$\%, while for coefficient $c$ it is $\pm 0.051$\%.

\textbf{Result of simulations for $z=5z_{\text{R}}$:} From visual analysis of the left and right ends of distribution one can say that $7/13$ tail provides a better fit in accordance with the theory. The final sum of the squares of the residuals for the fit in the region $I \in [10;50]$ with $a I^{7/12} + b$ is $\approx 0.2$, while for the $c I^{7/13} + d$ it is $\approx 3\times 10^{-2}$. Root mean square of the residuals are $\approx 3.7\times 10^{-2}$ and $\approx 1.5\times10^{-2}$ correspondingly. Asymptotic standard error for coefficient $a$ is $\pm 0.10$\%, while for coefficient $c$ it is $\pm 0.041$\%.

\section{Conclusion}
\label{sec:discussion}
We conclude that our numerical results confirm the analytical theory and determine numerical factors which were not reported previously. Even more, the case $z=3z_{\text{R}}$ suggests that for $z \ge 2.5z_{\text{R}}$, meaning $\sigma_R^2 > 5$ the $\beta=7/13$ tail is a relatively good fit. 
\begin{figure}
\begin{center}
\includegraphics[width=0.45\textwidth]{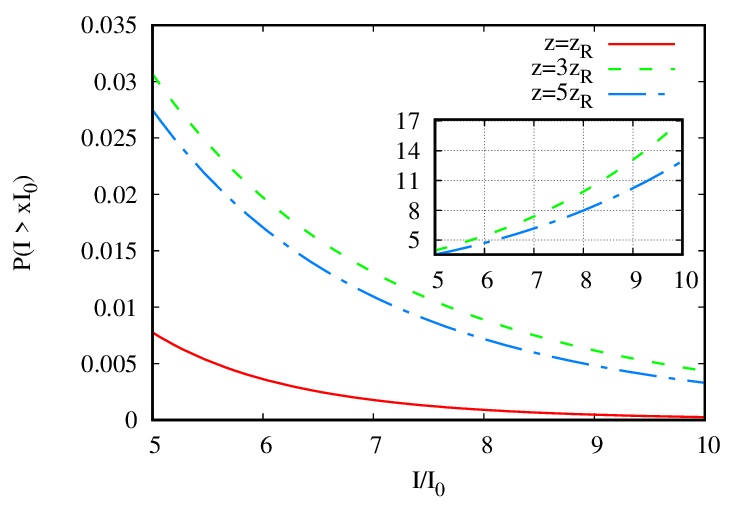}
\end{center}
\caption{Probability $P(I\ge x I_{0})$ to get relative intensity $I/I_0$ higher than some value $x$ for different distances. One can see that these probabilities are significantly higher in the case of moderate ($z=3z_R$) and strong ($z=5z_R$) scintillations, which are described by $\beta=7/13$ tail, with respect to the $\beta=7/12$ tail, describing weak scintillations case $z=z_R$. Inset shows the fraction $P(I\ge x I_{0}, z)/P(I\ge x I_{0},z=z_R)$ as a function of $x=I/I_0$ (colour coding is the same as in the main picture), demonstrating that the difference is about order of magnitude even for these relatively moderate range of maximum intensities $5\le I/I_0\le 10$.}
\label{erf_mult}
\end{figure}
It should be said, that although errors are relatively small for both fits in all of the considered cases, these functions are in the exponent and even this small difference in fit errors influence the evaluation of probabilities of rare events dramatically. This is demonstrated in Fig.~\ref{erf_mult}, which shows the analog of $\erf$-function, specifically probability to get intensity $x$-time higher than the average value $I_0$:
\begin{equation}
\label{erf_analog}
P(I\ge x I_{0}) = \int\limits_{I}^{+\infty} P(I)\D I.
\end{equation}
Normally it is desired to deliver at least about $30\%$ of the initial intensity to the target, so taking into account that on average in some typical atmospheric conditions for the beam with the waist $1-2$ cm at the distance of 7 km typical realization gives around few percents of initial intensity~\cite{Lushnikov2018}, one needs to wait for rare realization with $5-10$-times higher intensity in a speckle. The probability of such a fluctuation is, obviously, strongly influenced by tail of PDF and given by the function~\eqref{erf_analog}.  
This function was computed numerically using integration by Simpson's method (starting from the tail to $I$, in order to avoid loss of significance due to floating point number representation) for every of the PDFs shown in Figs.~\ref{fig:z_1screen20}-\ref{fig:z_5screen20}. Inset shows the relative difference $P(I\ge x I_{0}, z)/P(I\ge x I_{0},z=z_R)$ for the cases of moderate $z=3z_R$ and strong $z=5z_R$ scintillations (well described by $\beta=7/13$ tail) with respect to the weak scintillations case $z=z_R$ (corresponding to $\beta=7/12$ tail). One can see that using different asymptotics for the tail of the PDF results in about order of magnitude difference in estimation of the probability of the desired rare fluctuation of intensity.

In conclusion, we have numerically obtained the intensity PDF of a light beam propagating through a turbulent medium using parameters which are typical for current applications in atmosphere. We focused on three cases corresponding to the regimes of moderate to strong scintillations. Our setup enabled us to treat the beam as a plane wave in the main approximation. Then, it is possible to compare the results of the simulations with the analytical results presented in~\cite{KL23,KL24, KL25, KL25UFN}. The agreement between the two is quite good, and we have confirmed the existence of two different ``fat tails'' in the PDF, with stretched exponents from the analytical predictions. We performed analysis of probability to get intensity higher than average value numerically and demonstrated that it is crucial to use the correct asymptotics for PDFs fat tails as corresponding probability estimations differ by order of magnitude in the range of intensities' fluctuations interesting for applications.

There are also some other aspects that can be explored within the context of our simulations. One can investigate shapes of the spikes (bright spots) for a given value of $I$. Additionally, one can examine the impact of the initial profile's shape on the statistical characteristics of $I$. Some preliminary results concerning this impact can be found in Ref. \cite{Aks19}. One can examine the role of inhomogeneity in a stratified medium. In addition to the statistical properties of $I$ one can examine ones of the power (integral intensity). All the problems are part of our future plans.

\begin{acknowledgments}
The authors thank the Ministry of Science and Higher Education of the Russian Federation for the support. We are grateful to  F.\,A.~Starikov for valuable discussions. We acknowledge the computing time provided to us at computer facilities at Landau Institute. Also authors would like to thank developers of FFTW~\cite{FFTW3}, Gnuplot~\cite{Gnuplot}, and the whole GNU project~\cite{GNU} for developing, and supporting this useful and free software.
\end{acknowledgments}

\section*{Author Declarations}
\subsection*{Conflict of Interest Statement}
The authors have no conflicts to disclose.

\subsection*{Author Contributions}
{\bf I.\,V.~Kolokolov:} Conceptualization (equal); supervision (equal); writing - original draft preparation (supporting); writing - review and editing (equal).
{\bf A.\,O.~Korotkevich:} Supervision (supporting); software (lead); formal analysis (equal); writing - original draft preparation (equal); writing - review and editing (equal); visualization (equal).
{\bf V.\,V.~Lebedev:} Conceptualization (equal); supervision (equal); writing - original draft preparation  (equal); writing - review and editing (equal).
{\bf N.\,G.~Masnev:} Data curation (equal); formal analysis (equal); writing - original draft preparation (supporting); writing - review and editing (equal); visualization (equal).
{\bf I.\,A.~Vointsev:} Data curation (equal); formal analysis (equal); writing - original draft preparation (supporting); writing - review and editing (equal); visualization (equal).

\section*{Data Availability}
The data that support the findings of this study are available from the corresponding author upon reasonable request. The data consists of the intensity histograms (essentially intensity PDF) and is plotted in the figures in the article. Keeping $10^{8}$ realizations would require enormous storage space, so only intensity histograms (PDFs) are saved and used.


\end{document}